\documentclass[aps,prb,
twocolumn, 
               a4paper,amsmath,amssymb,superscriptaddress]{revtex4-1}

\usepackage[utf8]{inputenc}
\usepackage[english]{babel}
\usepackage{graphicx}
\usepackage{feynmp}
\usepackage{bm}
\usepackage{color}

\usepackage{color}
\definecolor{Green}{rgb}{0,0.7,0}

\usepackage{color}
\definecolor{Green}{rgb}{0,0.7,0}

\newcommand{\ET}{ $\alpha$-(BEDT-TTF)$_2$I$_3$}

\newcommand{\bk}{ \bm{k}}
\newcommand{\bkD}{ \bm{k}_{\rm D}}

\newcommand{\eD}{ \epsilon_{\rm D}}
\newcommand{\ep}{ \epsilon }
\newcommand{\tep}{ \tilde{\epsilon} }

\newcommand{\g}{ \gamma }
\newcommand{\bq}{ \bm{q}}

\newcommand{\muz}{\mu_0}

\newcommand{\BETS}{$\alpha$-(BETS)$_2$I$_3$}
\newcommand{\STF}{$\alpha$-(STF)$_2$I$_3$}
\newcommand{\ETet}{$\alpha$-(ET)$_2$I$_3$}

\newcommand{\stfb}{$\alpha$-(STF)$_2$I$_3$ }
\newcommand{\ETb}{$\alpha$-(ET)$_2$I$_3$ }
\newcommand{\betsb}{$\alpha$-(BETS)$_2$I$_3$ }

\begin{document}

\title{
 Thermoelectric Transport   of 
 Doped  Dirac Electrons Close to Merging 
in  Organic Conductor  $\alpha$-(STF)$_2$I$_3$ 
}

\author{Yoshikazu \surname{Suzumura}}
\email{suzumura.yoshikazu.k7@a.mail.nagoya-u.ac.jp} 
 \affiliation{Department of Physics, Nagoya University,
             Nagoya 464-8602, Japan}            
\author{Toshio \surname{Naito}}
\email{tnaito@ehime-u.ac.jp} 
 \affiliation{Graduate School of Science and Engineering, Ehime University, Matsuyama 790-8577, Japan}
\affiliation{
  Research Unit for Materials  Development 
 for Efficient Utilization and Storage of Energy (E-USE), 
Ehime University, Matsuyama 790-8577, Japan \\
}
\affiliation{
  Geodynamics Research Center (GRC), Ehime University, Matsuyama 790-8577, Japan }


\begin{abstract}
  We examine a thermoelectric transport  given by  
 the Seebeck coefficient $S$ 
  for   two-dimensional Dirac electrons with a doping $\rho$
   in a 3/4-filled organic conductor,  
 $\alpha$-(STF)$_2$I$_3$ 
 (STF = bis(ethylenedithio)diselenadithiafulvalene)).    
   The sign of $S$ being proportional to thermoelectric conductivity
   is determined by a competition between 
  the electron of conduction band and hole of  valence band, 
  which result in   negative and positive $S$,  respectively.
 At high temperature ($T$),  
      signs are given by  $S_x < 0$ and $S_y >0$,  
 where  $S_x$ ($S_y$)  denotes $S$ perpendicular (parallel) 
    to the molecular stacking  direction.   
 At low $T$,   
 $S_x \simeq S_y$ comes from a fact that 
  Dirac points are located  close to 
  a merging point of time reversal invariant  momentum (TRIM).  
 The doping $\rho$ exhibits  a noticeable effect to decrease $S$ at low $T$.  
 The  sign of $S$  is clarified  using   the spectral conductivity.  
 The present result of $S$ is compared with that of 
  Dirac electron of $\alpha$-(BETS)$_2$I$_3$,  which shows
 Dirac points located away from the TRIM.
\end{abstract}


\maketitle

\section{Introduction} 
 Since the discovery of two-dimensional massless Dirac fermions,
\cite{Novoselov2005_Nature438}
 the extensive studies  
 have been explored  in various materials. 
Especially,    Dirac electrons are noticeable 
  in organic conductor
 \cite{Kajita_JPSJ2014} 
\ET [BEDT-TTF=bis(ethylenedithio)tetrathiafulvalene]
  under  pressures. 
A tight-binding (TB) model, where  
   transfer energies are estimated from 
  the extended H\"uckel method,~\cite{Mori1984,Kondo2005} 
    displays the density of states 
  vanishing  linearly at the Fermi energy,
\cite{Kobayashi2004} 
   and the two-dimensional  Dirac cone with 
  a zero-gap state (ZGS).~\cite{Katayama2006_JPSJ75} 
 Such Dirac cone  was calculated  by  first-principles DFT calculation,
\cite{Kino2006} which has been  
 utilized  for studying  electronic properties of \ET\; under hydrostatic 
  pressures.\cite{Katayama_EPJ}

\begin{figure}
  \centering
\includegraphics[width=6cm]{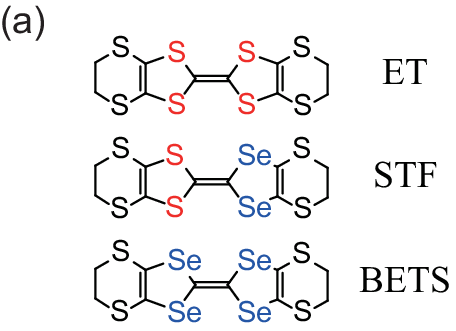} 
\includegraphics[width=6cm]{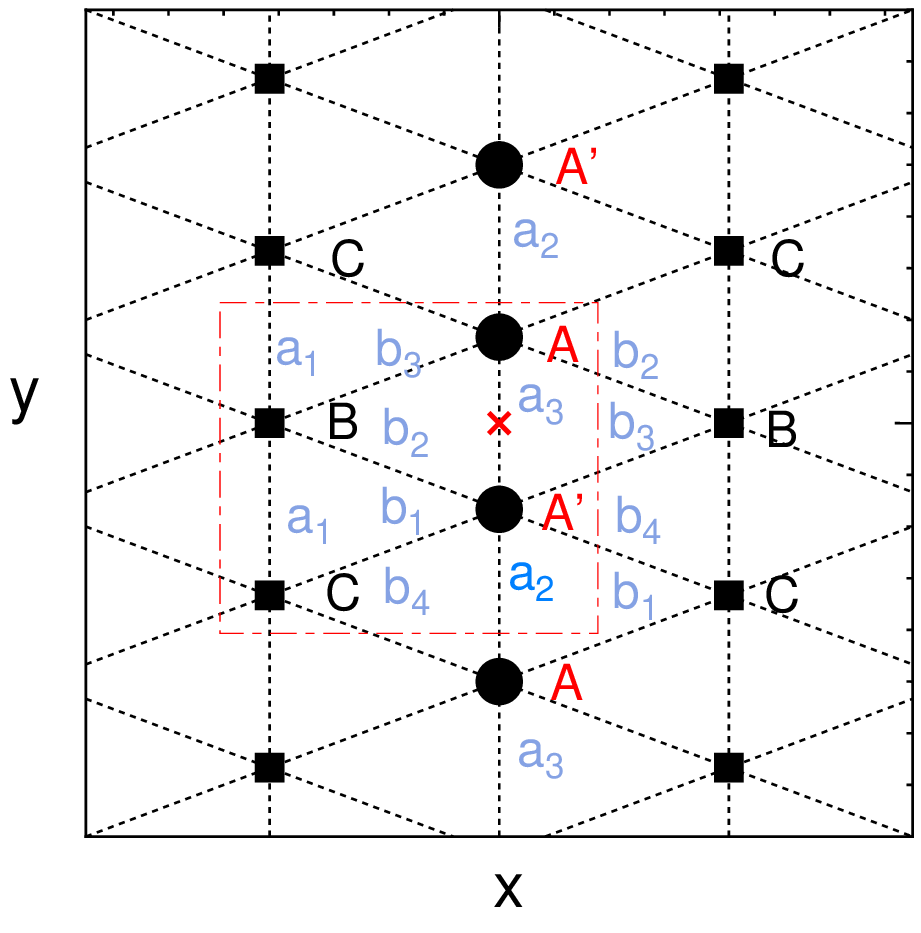} 
     \caption{(Color online)
(a) ET, STF, and BETS.
(b) A schematic crystal structure of  \stfb on the $x$--$y$  
(crystallographic $b$--$a$) plane. 
  A unit cell (dot-dash line), which forms a square lattice, 
   consists   of  four molecules A(red), A'(red), B and C. 
The cross denotes an inversion center located in the middle of  A and A'. 
  The stacking direction  corresponds to the $y$-axis (i.e., $a$-axis). Transfer energies  between  the nearest neighbor (NN) sites 
 are shown  by $a_1, \cdots, b_4$.
}
\label{fig1}
\end{figure}

There are   several  salts with an isostructure 
 in organic conductors,~\cite{Inokuchi1995}
$\alpha$-D$_2$I$_3$ (D = ET,   BETS and STF) as shown in Fig.~\ref{fig1}(a),
 where 
ET = BEDT-TTF, 
 BETS =  bis(ethylenedithio)tetraselenafulvalene
  and STF = bis(ethylenedithio)diselenadithiafuluvalene. 
 As a common feature, 
  an energy band with 
 a Dirac cone has been found for \ETet~\cite{Katayama2006_JPSJ75,Kondo2009}, 
 \BETS~\cite{Kitou2020,EPJB2020}, 
 and \STF~\cite{Naito15,Naito_Crystals}.

The conductivity (or  the  resistivity) 
 of Dirac electrons has been calculated 
 using a two-band model with 
 the conduction and valence bands.  
 For a half-filled band, 
 the static conductivity 
in the limit of  absolute zero temperature remains finite 
 with a universal value  owing to a quantum effect.\cite{Ando1998} 
At finite temperatures ($T$), 
the conductivity for $\Gamma \ll T$
increases 
 in proportion to $T$,~\cite{Neto2006} 
 where $\Gamma$ denotes   the damping  by the impurity scattering. 
Since   $\Gamma \sim$ 0.0003 eV for organic conductors,~\cite{Kajita_JPSJ2014}
 a  monotonous increase of 
  the conductivity at high  temperature ($T > 0.0005$ eV)
 is expected.
Noting   the  resistivity  of the organic conductor 
   shows  almost constant  at high temperatures,~\cite{Inokuchi1995} 
    the  scattering by  the acoustic phonon has been  proposed 
     as a possible mechanism.~\cite{Suzumura_PRB_2018} 
 Such a  mechanism  qualitatively explains  the $T$ dependence of  
 the conductivity of the actual  organic conductors with  the Dirac cone, 
 e.g. 
\STF~\cite{Naito_JPSJ}.
 
 There are several studies on 
  the Seebeck coefficient of  organic conductors. 
The formula of the Seebeck effects has been derived   using a linear 
 response theory.~\cite{Kubo_1957,Luttinger1964,Ogata_Fukuyama} 
  For \ETet, the coefficient has been observed  experimentally under  hydrostatic  pressure,~\cite{Tajima_Seebeck,Konoike2013}, which is 
   measured along   the $x$-direction (perpendicular to the molecular stacking axis)~\cite{Tajima_Seebeck}. 
  The calculation of the Seebeck coefficient $S_{\nu}$ was performed  along the $y$-direction,~\cite{Kobayashi_2020_ET} 
and  along the $x$-direction,~\cite{Suzumura_PRB_2023}.
 A model calculation using the transfer energies  obtained   by the extended H\"uckel method~\cite{Kondo2009} with  a previous first-principles calculation at ambient pressure\cite{Kino2006}  gives  
 a negative  Seebeck coefficient ($S_x < 0$),~\cite{Suzumura_PRB_2023}  whereas experimental results show  a positive Seebeck coefficient at finite temperatures.\cite{Tajima_Seebeck,Konoike2013}
 Then, using  a TB model obtained  from an $ab$ $initio$ calculation 
 with  the experimentally obtained crystal structure 
 at 1.76 GPa,~\cite{Kondo2009,Alemany}
 it was shown that   the Seebeck coefficients 
 in \ETb under hydrostatic pressure  are  positive 
 in both $x$- and $y$-directions~\cite{Suzumura_JPSJ_2024}
  indicating the hole-like behavior. 
Regarding  the Seebeck coefficient in \betsb, which  
 has been shown theoretically and experimentally,~\cite{Suzumura_PRB_2025,Furukawa_JPS}
 $S_x$ is negative 
 and 
$S_y$ changes sign from positive to negative  as the temperature decreases.

In this paper, we calculate  
the Seebeck coefficients of \stfb 
at ambient pressure  
 to examine the effect of  a possible doping  in organic  conductor.
 The coefficient displays the competition between conduction and valence bands 
 in contrast to the additve effect in the conductivity~\cite{Naito_JPSJ}. 
 We apply  a TB model with transfer energies,  
 which exhibits aniotropic  Dirac cone.~\cite{Naito_Crystals}
  The model provides  an electronic  state with   
     Dirac points       close to  merging, which has been  
       theoretically   shown in terms of the effective Hamiltonian. 
~\cite{Montambaux_2009a,Montambaux_2009b,Kobayashi_2011}
 The paper is organized as follows.
  In Sect. II,  our Hamiltonan is given, where  
  Dirac electrons  are shown  using      the energy band.  
  In Sect. III,      
 the $T$  dependence of the Seebeck coefficients $S_{\nu}$ 
 ($\nu$ =$x$ and $y$) is examined  
  by taking account of 
     a doping for the 3/4-filled band. 
  The spectral conductivity is shown to comprehend 
 the sign of $S_{\nu}$. 
Section IV is devoted to summary and discussion.

\section{Hamiltonian} 
We consider a two-dimensional Dirac electron system  given by,
\begin{equation}
H_{\rm total}= H_0 +  H_{\rm p} +  H_{\rm e-p} +H_{imp} \; . 
\label{eq:H_total}
\end{equation}
The spin is discarded and the unit of energy is taken as eV. 
 $H_0$ describes a TB model of  \stfb  
 consisting of four molecules per unit cell (Fig.~\ref{fig1}(b)), 
 which  is obtained as
\begin{eqnarray}
H_0 &=& \sum_{i,j = 1}^N \sum_{\alpha, \beta = 1}^4
 t_{i,j; \alpha,\beta} a^{\dagger}_{i,\alpha} a_{j, \beta} \nonumber \\ 
&=& \sum_{\bk}  \sum_{\alpha, \beta = 1}^4
 t_{\alpha, \beta}(\bk)  a^{\dagger}_{\alpha}(\bk) a_{\beta}(\bk) \; ,
\label{eq:H_TB}
\end{eqnarray}
 where $ a^{\dagger}_{i,\alpha}$ denotes a creation operator of
the electron with a molecule $\alpha$  [ = A(1), A'(2), B(3), and C(4))] 
 at the $i$-th site.  The Fourier transform gives  
$a_j = 1/N^{1/2} \sum_{\bk} a_{\alpha}(\bk) \exp[ i \bk \cdot \bm{r}_j]$, 
where $\bk = (k_x,k_y)$ and $N$ denotes a total number of the lattice.  
The lattice constant is taken as unity.
The quantity  $t_{i,j; \alpha,\beta}$ is the transfer energies given  
 by  $a_1, \cdots, b_4$  in Fig.\ref{fig1}(b). 
 which  are evaluated   as 
      $a_1$= 0.0535
      $a_2$= 0.132
      $a_3$= 0.0475
      $b_1$=-0.0295
      $b_2$= 0.295
      $b_3$=0.1415, and
       $b_4$ =0.009.~\cite{Naito_Crystals,Naito_JPSJ}
These energies have been estimated 
 using the following fact.~\cite{a2,a4}. 
In STF, 
the choice in 
the assignment of S or Se atoms for the inner chalcogen atoms
 produces orientational disorder,
 because  atoms on the left-hand side written in red 
in Fig.~\ref{fig1}(a)  can be S or Se. 
 The probabilities of these two patterns are exactly equal.

Equation (\ref{eq:H_TB})
 is diagonalized as 
\begin{eqnarray}
\sum_{\beta} t_{\alpha,\beta}(\bk) d_{\beta \g(\bk)}
   &=& E_{\g}(\bk) d_{\alpha \g} (\bk) \; , 
\label{eq:eq3}
\end{eqnarray}
where $E_1(\bk) > E_2(\bk) > E_3(\bk) > E_4(\bk)$. 
The Dirac point ($\bkD$) is calculated  from  
$E_1(\bkD) = E_2(\bkD) (= \eD)$.
 The ZGS is obtained,  when 
 $\eD$ becomes equal to  the chemical potential at $T$=0. 
  The chemical potential $\mu$ is determined by 
\begin{eqnarray}
 & & \frac{1}{4N} \sum_{\bk} \sum_{\gamma =1}^{4}  f(E_{\gamma}(\bk)-\mu)
  = 3/4 + \rho
  \label{eq:mu}
\end{eqnarray}
where  
 $\rho$ denotes a doping per unit cell 
 for a three-quarter-filled (3/4) band,  and 
 $f(\ep)= 1/(\exp[\ep/T]+1)$ with $T$ being temperature  in the unit of eV 
 and $k_{\rm B }=1$ 

Here we mention the effect of the doping 
 on the Seebeck coefficient, which  deviates   
  the chemical potential from that of 
  the 3/4  band [Eq.~(\ref{eq:mu})].
 Noting  the electron doping due to $I_3$ was introduced 
 in \ETb  to explain the experiment on the Hall 
 effect,~\cite{Kobayashi_Hall,Tajima_Hall}
  the Seebeck coefficient in \ETb has 
been examined.~\cite{YS_2026} 
As for \stfb in the organic Dirac electron systems, 
the donor-anion 
charge-transfer interactions have recently attracted increasing interest, 
 which 
leads to doping effects to alter the electronic structures and properties sometimes in a 
qualitative manner.~\cite{100, 101}

In Eq.~(\ref{eq:H_total}), the second term denotes  
  the harmonic phonon   given by  
 $H_{\rm p}= \sum_{\bq} \omega_{\bq} b_{\bq}^{\dagger} b_{\bq}$ 
 with $\omega_{\bq} = v_s |\bq|$ and  $\hbar$ =1,  while 
 the third  term is   an  electron-phonon (e-p) interaction,
  expressed as~\cite{Frohlich} 
\begin{equation}
 H_{\rm e-p} = \sum_{\bk, \g} \sum_{\bq}
   g_{\bq} c_\g(\bk + \bq)^\dagger c_{\g}(\bk) \phi_{\bq} \; ,
\label{eq:H_e-p}
\end{equation}
 with a coupling constant $g_{\bq}$ and 
 $\phi_{\bq} = b_{\bq} + b_{-\bq}^{\dagger}$,
 where 
$ c_\g(\bk) = \sum_\g d_{\alpha \g} c_{\alpha}(\bk)$.
The e-p scattering is considered 
 within  the same band (i.e., intraband) 
  due to the energy conservation with $v \gg v_s$, where 
  $v \simeq 0.05$~\cite{Katayama_EPJ} 
 denotes the averaged velocity of Dirac cone. 
The last term of Eq.~(\ref{eq:H_total}), $H_{\rm imp}$ denotes  
 a normal  impurity  scattering.

\begin{figure}
  \centering
\includegraphics[width=6cm]{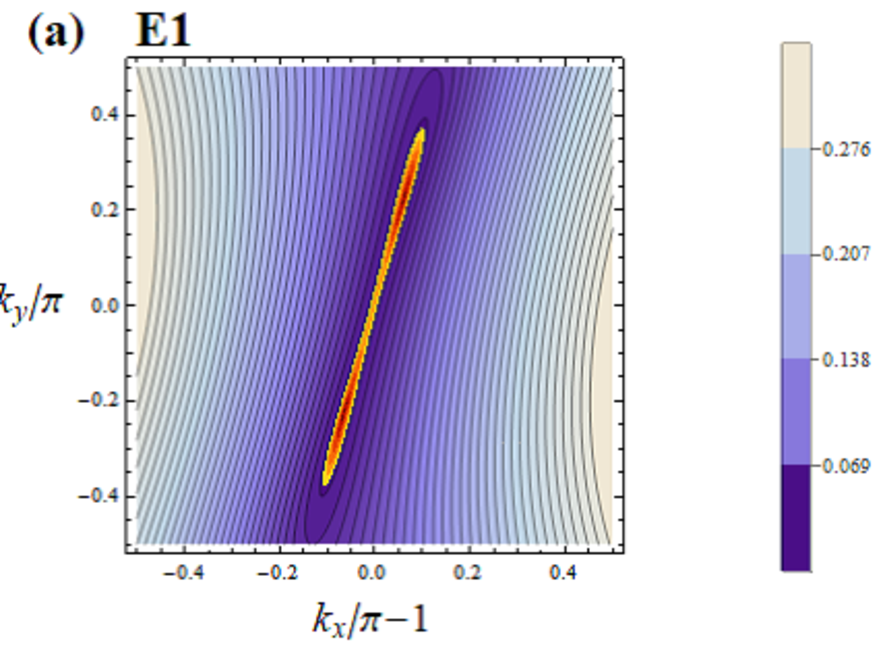}\\
\includegraphics[width=6cm]{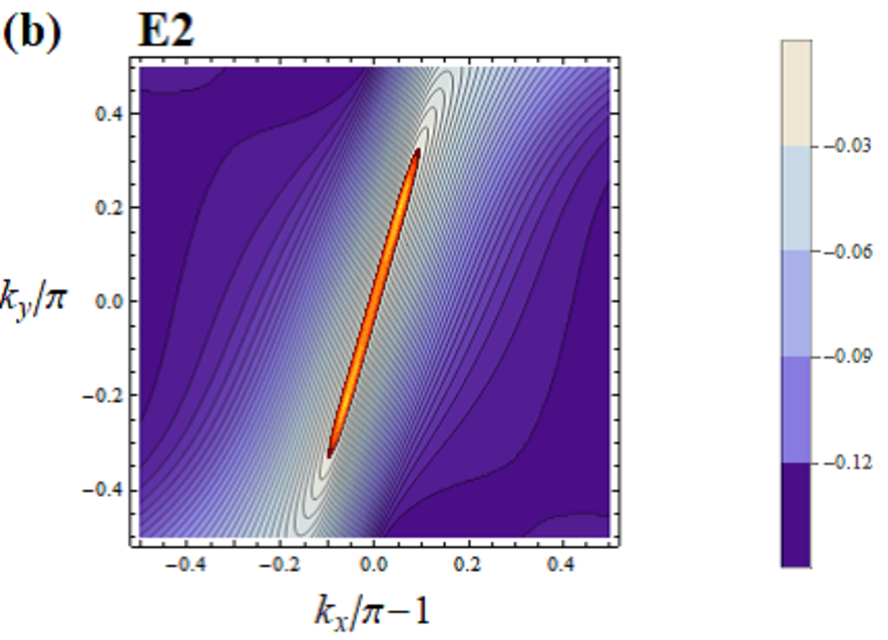}\\
  \caption{(Color online)
 (a) Conduction  band  $E_1(\bk)$  and (b) valence   band  $E_2(\bk)$ 
on the plane of $(k_x/\pi - 1, k_y)$,
 which are measured from the chemical potential $\muz \simeq 0.1728$. 
These two bands contact at Dirac points, 
$\bkD/\pi -(1,0) = \pm (0.06,0.21)$. 
 The  orange (red and yellow) region is given by 
 $0 < E_1(\bk) < 0.01$ for (a)
  and  $-0.01 < E_2(\bk) < 0$ for (b), respectively. 
The center corresponds to a TRIM X given by  $\bk = (\pi, 0)$. 
  }
\label{fig2}
\end{figure}

Figures \ref{fig2}(a) and \ref{fig2}(b)
   show the conduction and valence bands, 
 $E_1(\bk)$ and $E_2(\bk)$ 
  measured from the chemical potential ($\muz$)
 on the plane of the 1st Brillouin zone. 
 These two bands contact at the Dirac points given by 
     $\bkD  =  (1,0)\pi \pm (0.06, 0.21)\pi$, 
 which are   close to a merging point given by 
 a time reversal invariant momentum (TRIM),  X = $(\pi, 0)$. 
Note that  $E_1(\bk)-E_2(\bk)$  at $\bk = (\pi, 0)$ 
 is much smaller than those at 
   $\bk = (0, \pi)$ and $(\pi,\pi)$.    
The Dirac point  is found at  
 the minimum  and the maximum in 
$E_1(\bk)$  and $E_2(\bk)$,
  respectively, 
The contour, which passes through X, is found at  
  $E_1(\bk) = 0.007$ and $E_2(\bk)= -0.004$, respectively.
 By taking account of Van Hov singularity, 
  it is expected at low temperatures around  0.004 
  that  the contribution of the valence band is 
  larger than that of the conduction band. 
 The contour around the Dirac point shows the ellipse,
 which leads to a ratio of velocities  $v_x/v_y \sim 3.5$.
The ellipse is elongated to the direction toward the X point 
 and the  velocity along this direction is  much reduced. 
~\cite{Montambaux_2009a,Montambaux_2009b,Kobayashi_2011}
 
\section{Seebeck coefficient}

\subsection{Coefficient by linear response}

Using the  linear response theory,
~\cite{Kubo_1957,Luttinger1964}
 the electric current density 
$\bm{j} =(j_x,j_y)$ is obtained 
 from  the electric field $\bm{E} = (E_x, E_y)$
 and the temperature gradient $\nabla T$ as
$ j_{\nu} = L_{11}^{\nu} E_\nu  - L_{12}^{\nu} \nabla_\nu T/T ,$
The coefficients $L_{11}^{\nu}$ and $L_{12}^{\nu}$ denote 
the electric conductivity and 
the thermoelectric conductivity,  
 which are respectively written as,~\cite{Ogata_Fukuyama}

\begin{eqnarray}
L_{11}^{\nu} &=&  \sigma_{\nu}(T) = 
              \int_{- \infty}^{\infty} d \ep  
            \left( - \frac{\partial f(\ep - \mu) }{\partial \ep} \right)
         \times  
\sigma_{\nu}(\epsilon,T)  \; ,
        \nonumber \\
    \label{eq:L11}
                                           \\
 L_{12}^{\nu} &=&  \frac{-1}{e}
              \int_{- \infty}^{\infty} d \ep  
  \left( - \frac{\partial f(\ep -\mu) }{\partial \ep} \right)
         \times (\ep - \mu) \sigma_{\nu}(\ep,T)   
  \; . \nonumber  \\
          \label{eq:L12}
\end{eqnarray}
 The electric conductivity per spin 
 is given by  $\sigma_\nu(T)$. 
 In Eqs.~(\ref{eq:L11}) and (\ref{eq:L12}), 
 $\sigma_{\nu}(\epsilon,T)$ 
 denotes the spectral conductivity, which is expressed 
 in terms of the conduction band ($\g =1$) 
and valence band ($\g=2$).
\begin{eqnarray}
\sigma_{\nu}(\epsilon,T) &=&   
      \sum_{\gamma, \gamma'=1}^2\sigma_{\nu}^{\gamma \gamma'}(\epsilon,T)
                     \; ,          
  \label{eq:spectral}
\end{eqnarray}
 where the component 
 is expressed as
\begin{eqnarray}
 && \sigma_{\nu}^{\gamma \gamma'}(\epsilon,T)   = 
 \frac{e^2 }{\pi \hbar N} 
  \sum_{\bk}
  v^\nu_{\gamma \gamma'}(\bk)^* 
  v^{\nu}_{\gamma' \gamma}(\bk)   \nonumber \\
      & & \times 
     \frac{\Gamma_\g}{(\ep - E_{\gamma}(\bk))^2 + \Gamma_\g^2} \cdot 
 \frac{\Gamma_{\g'}}{(\ep - E_{\gamma'}(\bk))^2 +  \Gamma_{\g'}^2}
  \; ,  \nonumber \\
  \label{eq:spectral_comp}
\end{eqnarray}
 with $v^{\nu}_{\gamma \gamma'}(\bk)  =  \sum_{\alpha \beta}$
 $d_{\alpha \gamma}(\bk)^* 
   (\partial h_{\alpha \beta}/\partial k_{\nu})
 d_{\beta \gamma'}(\bk).$~\cite{Katayama2006_cond}  
 $h = 2 \pi \hbar$ and $e (>0)$ are  Planck's constant 
 and electric charge,  respectively.  
It should be noticed that the quantity $\Gamma_\gamma$ in Eq.~(\ref{eq:spectral_comp}) comes from the damping of the electron by  both the impurity scattering and the inelastic e-p scattering as described below. The former contribution is separated from the latter one  within the lowest order of perturbation.
In the present numerical calculation,  
  $\sigma_\nu(\ep,T)$ is  normalized 
 by $\sigma_0 = e^2/(\pi h)$.

Using $\sigma_{\nu}^{\gamma \gamma'}(\epsilon,T)$, 
 the Seebeck coefficient $S_\nu$ 
 is obtained  by 
\begin{eqnarray}
S_{\nu}(T) = \frac{L_{12}^\nu}{T L_{11}^{\nu}}
    =\sum_{\g, \g'} S_{\nu}^{\g\g'}(T) \; ,
     \label{eq:S}
\end{eqnarray}
where the component is expressed as 
\begin{eqnarray}
 && S_{\nu}^{\g\g'}(T) = \frac{1}{T L_{11}^{\nu}} 
                                     \nonumber \\
   && \times \frac{-1}{e} 
              \int_{- \infty}^{\infty} d \ep  
  \left( - \frac{\partial f(\ep - \mu) }{\partial \ep} \right)
        \cdot (\ep - \mu)  \sigma_{\nu}^{\g\g'}(\ep,T)
                    \; .       \nonumber \\
   \label{eq:S_comp}
\end{eqnarray}
  Note that the diagonal components of 
 $(\g,\g')$=(1,1) (conduction band)
      and (2,2) (valence band) give  the intraband contribution, which is 
 much larger than  the interband contribution of off-diagonal components $(\g,\g')$=(1,2) and (2,1). 
 
To calculate  Eq.~(\ref{eq:spectral_comp}), 
 we need 
 the relaxation rate $\Gamma_\g$ of electrons 
 in the $\g$ band.
 We take 
$\Gamma_{\g}  = \Gamma + \Gamma_{\rm ph}^{\g} \; ,$
 where $\Gamma$ denotes  the impurity scattering and  
 $\Gamma_{\rm ph}^\g$ comes from  the phonon scattering
 with an e-p coupling 
 $g_{\bq}$:~\cite{Suzumura_PRB_2018}

\begin{subequations}
\begin{eqnarray}
  \Gamma_{\rm ph}^\g &=& C_0R \times T|\xi_{\g,\bk}|
  \; ,
 \label{eq:eq16a}
        \\ 
R &=& \frac{\lambda}{ \lambda_0}
 \; ,  
 \label{eq:eq16b} 
\end{eqnarray}
 \end{subequations}
 where $\lambda = |g_{\bq}|^2/\omega_{\bq}$, 
    $\xi_{\g,\bk} = E_{\g}(\bk) - \mu$, 
    $C_0 = 6.25\lambda_0/(2\pi v^2)$ 
   and $\lambda_0/2\pi v = 0.1$.  
 $\lambda_0$ corresponds to  $\lambda$
  for an organic conductor\cite{Rice,Gutfreund}
and  
  $\lambda$ becomes  independent of $|\bq|$  for small $|\bq|$. 
  We take  $\Gamma = 0.0005$ and 
 $R$ as a parameter.

\subsection{ Doping effect on Seebeck coefficient }
\begin{figure}
  \centering
\includegraphics[width=7cm]{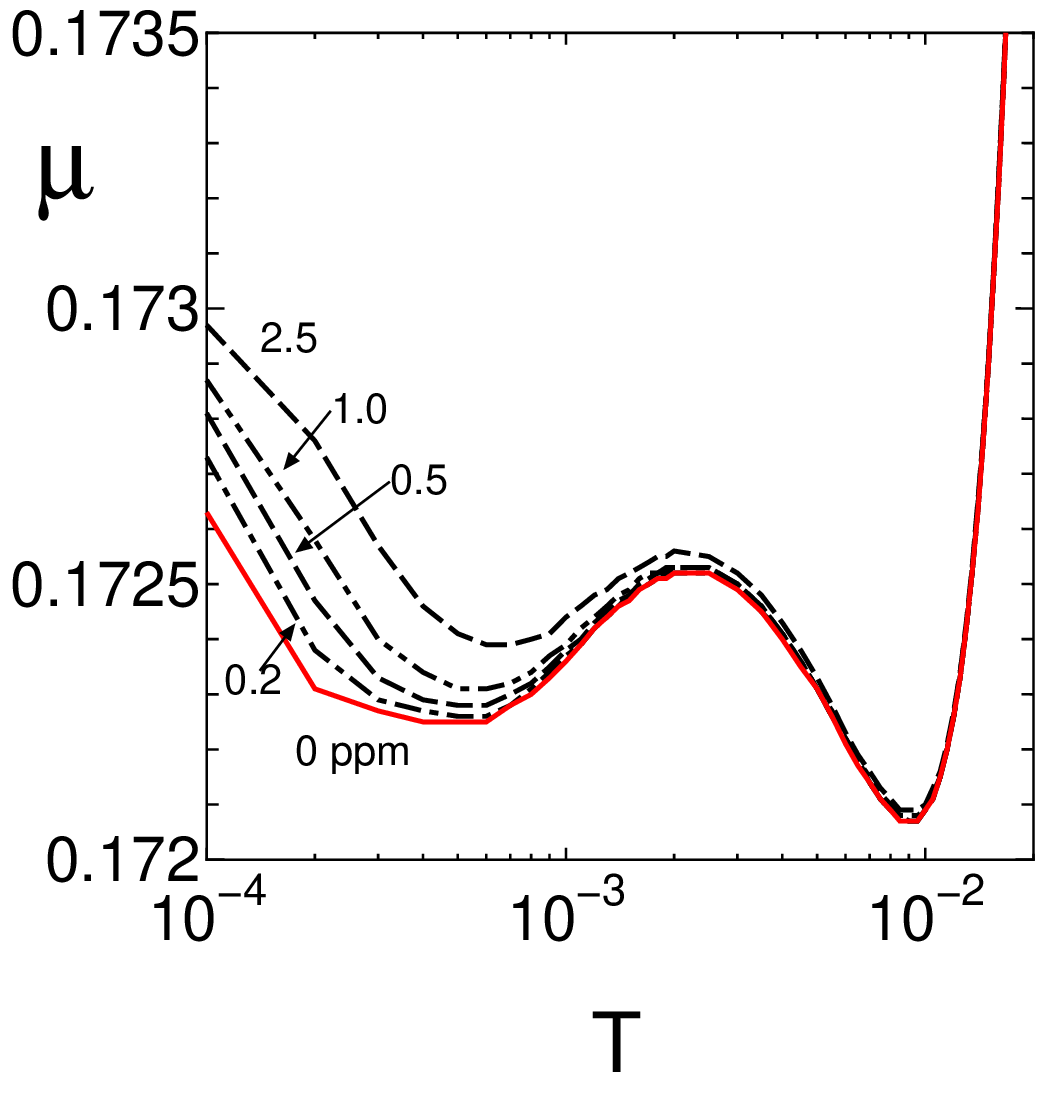}
     \caption{(Color online)
$T$  dependence of chemical potential 
 with fixed $\rho$ = 
0, 
 0.2, 
0.5, 
1.0, 
 and 2.5  ppm
}
\label{fig3}
\end{figure}

In Fig.~\ref{fig3},
 $T$  dependence of chemical potential is shown 
 for fixed $\rho$ = 0, 0.2, 0.5, 1.0,  and 2.5 ppm.
At low $T (<0.001)$,
$\mu$ as a function of $T$ decreases,   suggesting 
 the increase of $S_\nu$ with increasing $T$ due to 
 the increase of the contribution by the valence band.    
 For the fixed $T$, $\mu$ increases 
 with increasing $\rho$ due to the increase of the number of carriers.
 The difference in $\mu$ by varying  $\rho$ 
decreases with increasing $T$ suggesting that the effect of doping 
 is reduced by $T$.  
 The increase of $\mu$ for $T > 0.01$ comes 
 from the Van Hove singularity  of $E_1(\bk)$ and $E_2(\bk)$ 
 at X $= \bk = (\pi,0)$.

\begin{figure}
  \centering
\includegraphics[width=7cm]{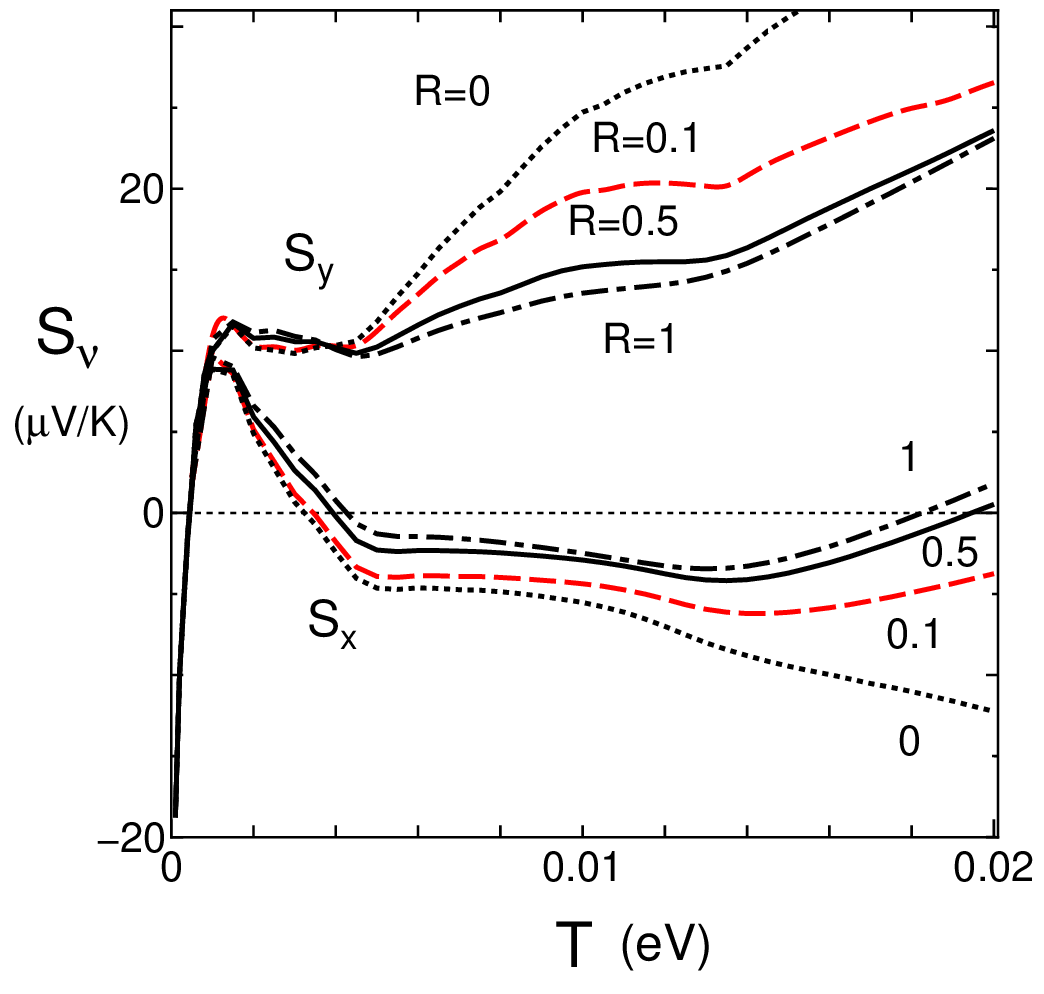}
  \caption{(Color online)
  $S_x$  and $S_y$   without doping as a function of
  $T$  ($0.0005 < T < 0.02$) with the fixed 
 $R$ = 0, 0.1, 0.5, and 1.
 }
\label{fig4}
\end{figure}

In Fig.~\ref{fig4},
 $S_x$  and $S_y$ are shown for $\rho = 0$  
 as a function of   $T$  ($0.0001 < T < 0.02$) with the fixed 
 $R$ = 0, 0.1, 0.5, and 1. 
For low $T ( < 0.0004)$,
    $S_x \simeq S_y < 0$  but 
 a small difference with  $S_y > S_x$ holds even 
 in the limit of $T \rightarrow 0$. 
Note that 
Figs.~\ref{fig2}(a) and \ref{fig2} (b) show 
 a behavior  close to merging with 
  a relation 
 $E_1(\bk) \sim - E_2(\bk)$ for $\bk \simeq \bkD$ 
 suggesting a possible $S_x \simeq S_y$ at low $T$, since
 the case of Dirac points  away from the TRIM. 
\cite{Suzumura_PRB_2025}
 shows the contour of $E_1(\bk)$ being 
 quite different from that of  $-E_2(\bk)$
 resulting in $S_x \not= S_y$.  
  $S_x$ increases  with  increasing $R$.  
$S_x (>0)$ takes a maximum at $T \simeq 0.001$. 
With further increasing of $T$, 
 $S_x$ takes a minimum except for $R$ = 0.
$S_y ((>0)$ is larger than $S_x$ 
 and shows the visible increase for $0.005 < T$. 
 $S_y$ decreases with  increasing $R$. 
It is noticed that $S_x < 0$ and $S_y > 0$   
 for a wide range of  $0.005 < T $, which 
  has   a common feature with that of BETS.   
  Both are salts obtained at ambient pressure. 
However there is a difference at low temperatures. 
STF shows $S_y \simeq  S_x$ for $T < 0.001$, 
 while BETS shows $S_x <  S_y < 0$ for $T < 0.004$.~\cite{Suzumura_PRB_2025}
  \\

\begin{figure}
  \centering
\includegraphics[width=7cm]{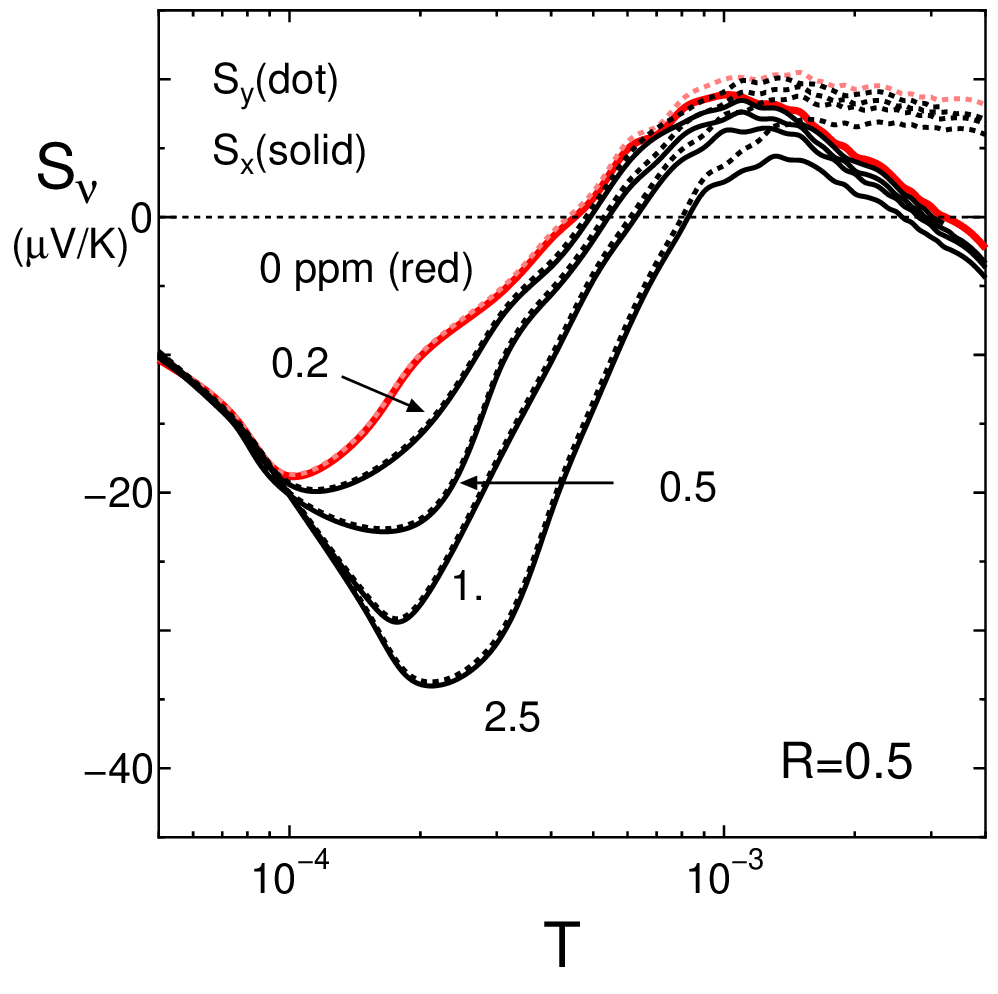}
     \caption{(Color online)
$T$  dependence of the   Seebeck coefficient $S_\nu$ 
  with the fixed doping 0, 0.2, 0.5, 1.0 and 2.5.
  $R$ = 0.5. 
 The solid line (dot line) denotes  $S_x$ ($S_y$).
 The minimum of $S_\nu$ is decreased  by  $\rho$, 
 which enhances  the contribution of the conduction band. 
}
\label{fig5}
\end{figure}

Now   the Seebeck coefficient is studied   
 in the presence of the 
   small doping $\rho$, which  provides  a slight increase of 
  the chemical potential.
 Figure  \ref{fig5} shows  
 $T$  dependence of   Seebeck coefficient $S_\nu$ 
  with the fixed doping $\rho$ = 0,  0.2, 0.5, 1.0, and 2.5 ppm, where 
  $R=0.5$.
    The region of $0.00005 < T < 0.004$ 
 is calculated, 
 since  the  effect of small doping appears at low $T$. 
 Note that 
 $S_\nu$ with $R$ = 0.5 is  almost the same  as that with  $R$= 0 
  in such low $T$ region.    
 In case of $\rho =0$, 
 as shown in Fig.~\ref{fig4}, 
$S_y \simeq S_x$ for $T < 0.001$ and 
 $S_y > S_x$ for $T > 0.001$.   
 In case of a finite  $\rho$, 
     a  noticeable reduction of $S_\nu$ is found  
   for $0.0001 < T < 0.001$.  
 With increasing $T (> 0.0001)$, 
  $S_\nu$  takes a minimum, which 
 is discussed in the next subsection.
At low $T (< 0.001)$, the difference between $S_x$ (solid line) 
 and $S_y$  (dot line) is much smaller than 
 that of high $T$. 
 For lower $T < 0.0001$,  $S_{\nu}$  with  several choices of  $\rho$ is 
   almost eqaul to  that with $\rho$ = 0 
    and  is expected as $|S_\nu| \rightarrow 0$ 
  at $T \rightarrow 0$.
The effect of $\rho$ on $S_x$ becomes negligibly small 
for $T (> 0.002)$. 
With increasing $\rho$, $T_0$ defined by $S_\nu(T_0)=0$ increases.    
 The difference in $T_0$ 
  between $S_x=0$ and $S_y=0$ is small but finite.
Finally we note 
 that the  increase of $T_0$ by $\rho$ shows  the increase of 
 the region of $S_\nu < 0$ leading to  
 the enhancement of the contribution of the conduction band. 

\subsection{Spectral conductivity}
\begin{figure}
  \centering
\includegraphics[width=7cm]{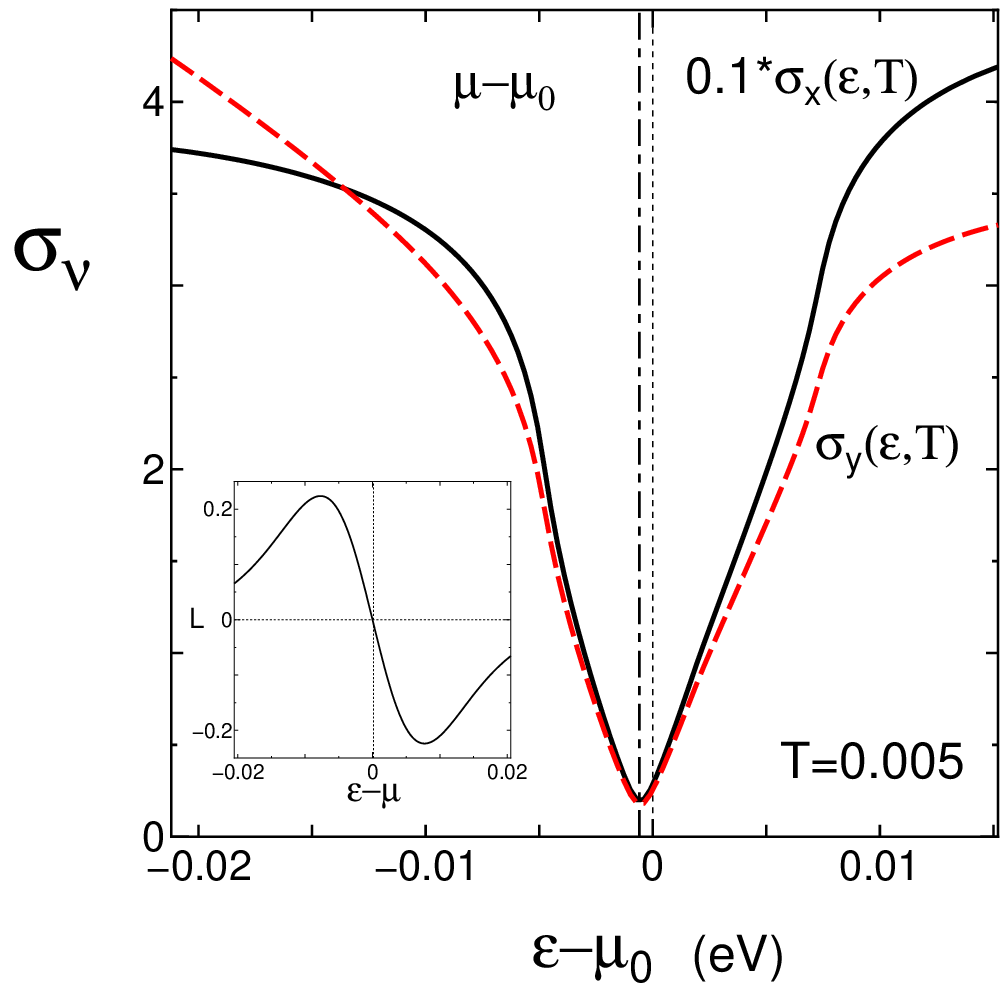}
     \caption{(Color online)
Spectral conductivity $\sigma_{\nu}(\ep,T)$ 
 normalized by $\sigma_0$  as a function of 
 $\ep - \mu_0$, 
 Temperature is fixed at $T = 0.005$. 
  The vertical line (dot dash) corresponds to 
 $\mu - \mu_0 = - 0.0006$ at $T = 0.005$. 
 The inset denotes $L = L(\ep)$  
 as a function of  $\ep - \mu$  for  $T = 0.005$,  
where $L$ takes  a  minimum  (maximum) at 
 $\ep - \mu = \ep_m (- \ep_m)$ with $\ep_m \simeq 0.008$.
The range of $\ep - \mu$ in Eq.~(\ref{eq:S_prod}) is given approximately 
for $|L(\ep)|$ being larger  than a half of the maximum.
}
\label{fig6} 
\end{figure}

In order to examine the sign of S$_{\nu}$, 
   Eq.~(\ref{eq:L12})  is rewritten as,~\cite{Suzumura_PRB_2025}
\begin{eqnarray}
 L_{12}^\nu = \frac{1}{e} \int d \ep \; L(\ep) \cdot \sigma_{\nu}(\ep,T) \;, 
 \label{eq:S_prod} 
\end{eqnarray}
 where $\sigma_\nu(\ep,T)$ denotes the spectral conductivity 
 given by  Eq.~(\ref{eq:spectral}) 
 and $L(\ep)$ is defined by 
 \begin{equation}
 L(\ep) =  \left( \frac{\partial f(\ep-\mu) }{\partial \ep} \right) (\ep-\mu) 
  \; .
 \label{eq:Factor} 
\end{equation} 
 $L(\ep)$ is the odd function of $\ep - \mu$ 
 and  takes a minimum and a maximum at $\ep_m$ and $- \ep_m$, respectively,  
 where    $\ep_m$ increases with increase of $T$. 
 From Eq.~(\ref{eq:S_prod}), 
 the sign of $S_\nu$  and also $L_{12}^\nu$ at 
 a fixed temperature  is obtained.  
 Figure \ref{fig6} shows  the spectral conductivity 
     $\sigma_\nu(\ep,T)$  as a function of $\ep - \muz$ for $T$ = 0.005,
 which is taken to comprehend  $S_y > 0$ and $S_x < 0$ in Fig.~\ref{fig4},
 The chemical potential is shown by the dot-dash line
      with    $\mu - \muz = -0.0006$, where 
  $\muz$  denotes  $\mu$ at $T = 0$. 
The inset  shows  $L(\ep)$ for $T$ = 0.005,
     which is the odd function of $\ep - \mu$.

 Since $\sigma_\nu(\ep,T)$  takes a minimum at $\ep-\muz \simeq -0.0013$, 
 $|L(\ep)\cdot\sigma_\nu(\ep,T)|$ 
  is not symmetric with respect to $\ep = \mu$. 
The sign of $S_\nu$ and $ L_{12}^{\nu}$ is determined by 
  the integral of $\sigma_\nu(\ep,T) \cdot L(\ep)$  with respect to $\ep$, 
 which is understood from  
  Fig.~\ref{fig6} under the allowed range of $\ep$ 
 in  the inset.
Using $\tep \equiv \ep - \muz > 0$, 
  the sign of $S_{\nu}$ and $L^\nu_{12}$ is obtained as follows.  
For $T > 0.004$,
 the result of  $S_x < 0$ is obtained from   the dominant contribution 
  of  the electron band,  demonstrating that  
   $\sigma_x(\tep + \muz,T)$ 
  is  larger than    $\sigma_x(-\tep + \muz,T)$. 
  In a similar way, 
 the result of  $S_y > 0$ is obtained from   the dominant contribution  
 of  the valence band,  demonstrating that 
   $\sigma_y(-\tep + \muz,T)$ 
  is  larger than    $\sigma_y(\tep + \muz,T)$. 
 We note that $S_y \simeq S_x < 0$ at low temperature ($T < 0.0004$) 
  is also understood from 
 $\partial \sigma_\nu(\ep,T)/\partial \ep > 0$
 at $\ep = \mu$~\cite{Suzumura_PRB_2023}. 

Finally, we discuss a minimum of $S_\nu (< 0)$ in Fig.~\ref{fig5}, which 
 is found for $T < 0.0005$. 
For such low $T$, $S_\nu $  can be expanded in terms of $T$ as, 
\cite{Suzumura_PRB_2023}
  $ S_\nu =  - (\pi^2/3) \sigma_{\nu}^{'} T /\sigma_{\nu} + \cdots$,
 where 
  $ \sigma_{\nu}^{'} = \partial \sigma_{\nu}(\ep,T)/\partial \ep |\ep=\mu$
 and $\sigma_\nu = \sigma_\nu(\mu,T)$.
 $\sigma_{\nu}^{'} = 0$ at $\mu = \mu_{\rm min}$ and increases 
  for $\mu > \mu_{\rm min}$, where $\mu_{\rm min} - \muz \simeq - 0.001$. 
 The minimum at $T = T_{\rm min}$ is obtained from 
 the following competition. 
For lower $T$ below  $T_{\rm min}$, $|S_\nu|$ increases in proportion to $T$, 
 since $T$ dependence of $\sigma_\nu^{'}$ and $\sigma_\nu$     
 can be  neglected. 
For higer $T$ above   $T_{\rm min}$, the decrease of $\sigma_\nu^{'}$ 
due to the decrease of $\mu$ becomes stronger than the increase 
 by $T$.

\section{Summary and Discussion} 
In summary, we examined  the $T$ dependence of   
  Seebeck coefficient 
  for Dirac electrons in organic conductor \stfb  at ambient pressure. 
 The Seebeck coefficient at high  $T$ shows   
     $S_x < 0$ and $S_y >0$, while that at low $T$ 
   shows   $S_x \simeq S_y <0$. 
The doping gives the decrease of $S_{\nu}$ 
 suggesting  the increase  of the contribution of  the conduction electron.   
 The  sign  of $S_\nu$  has been  clarified  using  
 the spectral conductivity.
 The magnitude of Seebeck coefficient shows  small anisotropy 
   in contrast to    the conductivity. 
The anisotropy of $S_\nu (=L^{\nu}_{12}/L^{\nu}_{11}T)$ is small, since  
 the spectral conductivity exists in both $L_{12}$ and $L_{11}$. 
 
 Here we compare $S_\nu$ of \stfb with that of \BETS, 
 where both are observed  at ambient pressure   
 and show the sign of $S_y > 0$ and  $S_x < 0$  at high temperature. 
 The former $|S_x|$ is small  and shows almost constant 
 with respect $T$, while the latter 
    $|S_x|$ is larger and decreases  with increasing  $T$.
 The difference between  $|S_x^{11}|$ and $S_x^{22}$ 
 in \stfb  
   is smaller than 
    that of \BETS.~\cite{Suzumura_PRB_2025}
 This is ascribed to the difference in 
 the spectral conductivity $\sigma(\ep,T)$, which consists of  
 the conduction band $(\ep > \mu)$  
 and the valence band $(\ep < \mu)$. 
 In fact, a ratio of the former  $\sigma_x (\ep > \mu)/\sigma_x(\ep<\mu) (> 1)$ 
  is  smaller than the  latter one.

\acknowledgements
One of the authors (YS)  thanks N. Tajima 
 for useful discussions. 
This work was partially funded by a Grant-in-Aid for Scientific Research
(22H02034 and 26K22775) from the JSPS.





\end{document}